\documentclass[11pt]{article}
\usepackage[margin=1in]{geometry}
\usepackage[utf8]{inputenc} 
\usepackage[T1]{fontenc}    
\usepackage{cite}
\usepackage{amsmath,amssymb,amsfonts}
\usepackage{graphicx}
\usepackage{textcomp}
\usepackage{wrapfig}
\usepackage{url}
\usepackage{booktabs}       
\usepackage{microtype}      
\usepackage{hyperref}       

\title{Time-Resolved Full-Spectrum Decoding for Quasi-BIC Metasurface Biosensing}

\author{%
Donny, Liangpu Liu\thanks{Department of Electronic \& Electrical Engineering, University College London, Roberts Building, Torrington Place, London WC1E 7JE, United Kingdom (e-mail: liangpu.liu.25@ucl.ac.uk).}
\and A. Sila Okcu\thanks{Center for neXt-generation Communications (CxC) Group, Department of Engineering, University of Cambridge, Cambridge CB2 1PZ, United Kingdom (e-mail: aso32@cam.ac.uk).}
\and Ozgur B. Akan\thanks{Center for neXt-generation Communications (CxC) Group, Department of Engineering, University of Cambridge, Cambridge CB2 1PZ, United Kingdom (e-mail: oba21@cam.ac.uk); and Center for neXt-generation Communications (CxC), Department of Electrical and Electronics Engineering, Ko\c{c} University, Istanbul 34450, Turkey (e-mail: akan@ku.edu.tr).}
}

\date{}

\begin{document}

\maketitle

\begin{abstract}
Accurate protein concentration estimation using optical metasurface biosensors requires both sensitive optical responses and effective interpretation of molecular binding dynamics. Conventional resonance tracking captures wavelength shifts but discards additional information contained in the evolving spectral shape. In this work, we investigate time-resolved full-spectrum decoding using a simulation-based quasi-bound-state-in-the-continuum (quasi-BIC) metasurface biosensing framework. Four metasurface geometries are compared under similar resonance conditions, revealing that bulk refractive-index sensitivity does not necessarily correspond to sensitivity to an adsorbed protein layer. For a representative double-ellipse geometry, stochastic Langmuir binding dynamics are coupled with a thickness-calibrated Fano model to generate noisy wavelength--time spectra of alpha-fetoprotein (AFP) adsorption. Two peak-based decoders are compared with rank-2 bilinear regression and a two-dimensional convolutional neural network (2D CNN) operating on the full spectral response.
Across all three acquisition noise levels, both full-spectrum methods outperform peak-based tracking, with the 2D CNN consistently achieving the lowest RMSE (0.0857--0.0871 in $\log_{10}(C/\mathrm{M})$). Concentration-resolved Cram\'er--Rao analysis further reveals reduced estimation information and increasing prediction bias at low concentrations. These findings demonstrate that exploiting the complete dynamic optical response can improve concentration estimation beyond conventional resonance tracking, while highlighting the need for experimental validation.
\end{abstract}


\section{Introduction}

Accurate detection and quantification of biomolecules are essential for medical diagnostics, disease monitoring, and biological research. Optical biosensors offer a promising approach by enabling label-free detection of molecular interactions through changes in the optical properties of a sensing surface. Among these platforms, resonant optical metasurfaces provide compact and highly sensitive structures that convert changes in the local dielectric environment into measurable spectral responses \cite{watanabe2023nanogap,yang2025exploring}. Dielectric metasurfaces supporting quasi-bound states in the continuum (quasi-BICs) are particularly attractive because their narrow resonances and confined electromagnetic fields enhance sensitivity to changes near the sensor surface \cite{hsu2016bic,koshelev2018asymmetric}.

Conventional metasurface biosensors commonly quantify these changes by tracking shifts in the resonance wavelength \cite{watanabe2023nanogap,lin2025dualband}. However, resonance shifts depend on both the amount and spatial distribution of bound molecules and can also be affected by temperature variations, changes in the surrounding medium, and nonspecific adsorption \cite{loyez2023whispering}.
Monitoring the resonance wavelength over time provides additional information about molecular binding dynamics \cite{toma2023sensitive}. Nevertheless, peak tracking reduces each measured spectrum to a single wavelength, discarding information contained in its shape, linewidth, and amplitude. Time-resolved full-spectrum measurements retain these features throughout the binding process and may therefore improve concentration estimation, and machine learning offers a means of extracting concentration-dependent patterns from the resulting measurements. Although neural networks have been applied to refractive-index prediction using metasurface spectra \cite{hasan2025all}, the potential of combining spectral shape and binding dynamics to improve concentration estimation remains less explored.
\begin{figure*}
    \centering
    \includegraphics[width=0.8\linewidth]{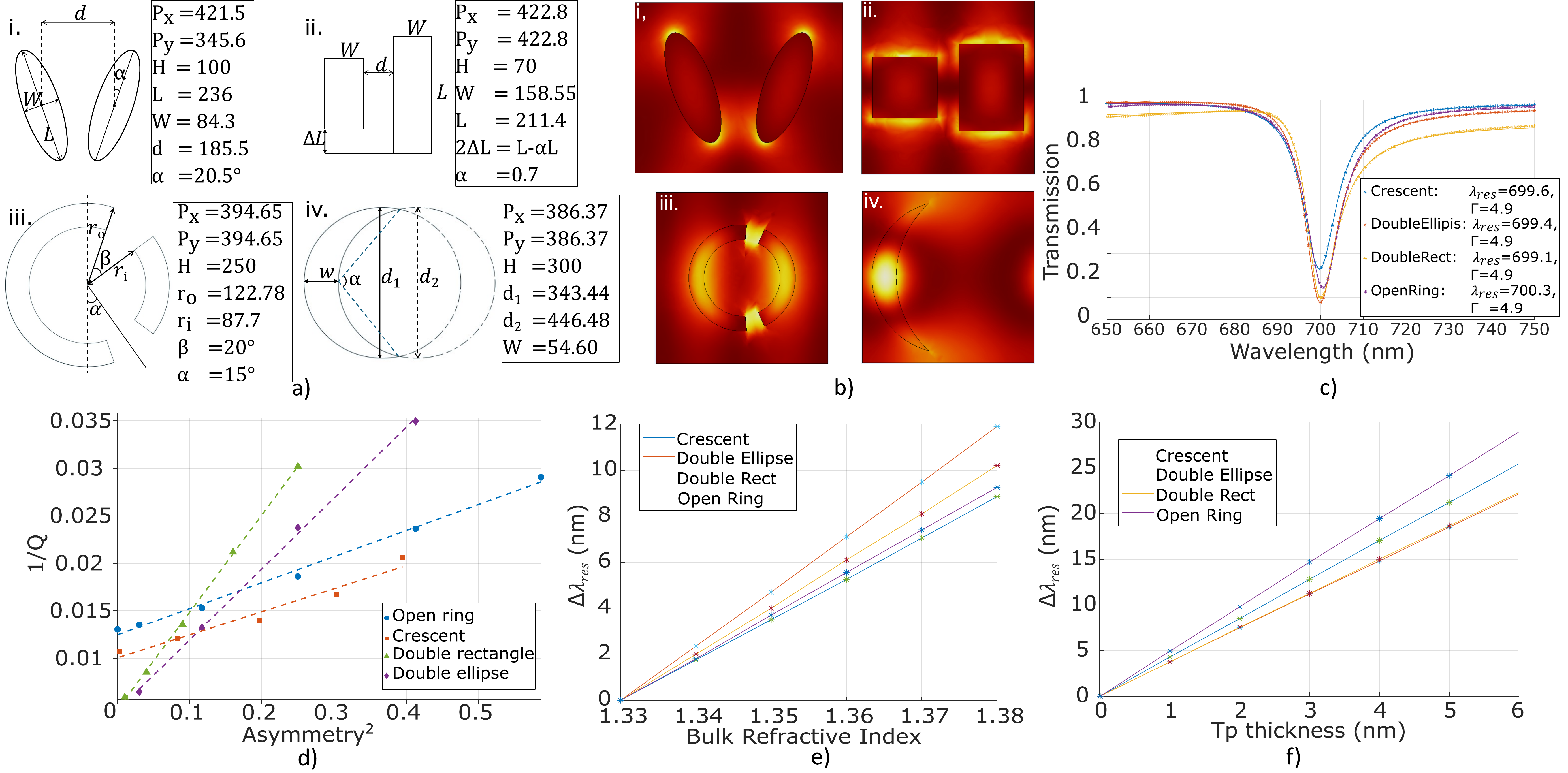}
    \caption{Comparison of four quasi-BIC metasurface geometries. (a) Unit-cell designs: (i) double ellipse, (ii) double rectangle, (iii) open ring, and (iv) crescent. The metaatom asymmetry is controlled by $\sin\alpha$ in designs (i), (iii) and (iv), and by $\alpha$ in design (ii). Dimensions are in nm unless labeled as angles. (b) Corresponding resonant electric-field distributions. (c) Simulated transmission spectra with resonances aligned near 700 nm and comparable linewidths; legend values in nm. (d) Inverse quality factor, \(1/Q\), versus squared asymmetry, with dashed lines indicating linear fits. (e) Resonance shifts with bulk refractive index (1.33--1.38). (f) Resonance shifts with effective protein-layer thickness, \(t_p\) (1--6 nm).}
    \label{fig:metasurface}
\end{figure*}

In this work, we develop a simulation-based framework for protein concentration estimation using time-resolved transmission spectra of a quasi-BIC metasurface. We first systematically compare four metasurface geometries under comparable resonance conditions to investigate how their bulk refractive-index and protein-layer sensitivities differ. This comparison highlights the importance of surface-specific sensitivity in metasurface biosensing and provides the basis for selecting a representative geometry for subsequent spectral decoding. For the selected geometry, a thickness-calibrated Fano model describes the optical response, the Langmuir model \cite{swenson2019langmuir} describes molecular association and dissociation, and Monte Carlo sampling simulates stochastic protein binding. These models generate wavelength--time spectra for alpha-fetoprotein (AFP) concentrations under fixed association and dissociation rate constants with controlled noise. Two peak-based decoders, Langmuir fitting and support-vector regression (SVR), are compared with two full-spectrum decoders, rank-2 bilinear regression and a two-dimensional convolutional neural network (2D CNN).

The study also evaluates whether retaining the full spectral response improves concentration prediction and robustness to acquisition noise. In addition to aggregate prediction errors, concentration-resolved performance is compared with a model-based Cram\'er--Rao Bound (CRB) to assess the information available for concentration estimation under the assumed statistics. This analysis identifies the concentration ranges in which full-spectrum decoding is most effective. The code for this project is available at \url{https://github.com/Donny-bla/MetasurfaceLangmuirDynamics}.

\section{Metasurface design}
\label{design}
Unlike bulk refractive-index sensing, surface-based biosensing detects optical changes caused by molecules adsorbed near the metasurface. Consequently, a geometry with high bulk sensitivity does not necessarily provide high sensitivity to a thin protein layer. To compare these responses, we investigated four quasi-BIC metaatom geometries, comprising the double ellipse \cite{yesilkoy2019ultrasensitive}, double rectangle \cite{che2024ultrasensitive}, crescent \cite{wang2021all}, and open ring \cite{sun2025optical}. Figure~\ref{fig:metasurface}(a) presents their geometries and asymmetry parameters. Protein adsorption was represented by a uniform layer of effective thickness $t_p$ on the water-exposed surfaces. The corresponding surface-layer sensitivity is defined as the change in resonance wavelength per unit change in protein-layer thickness.

The four geometries were simulated using the Electromagnetic Waves, Frequency Domain interface in COMSOL Multiphysics 6.4 \cite{comsol2025}. Each model comprised a $0.4\,\mu\mathrm{m}$ substrate beneath a $0.5\,\mu\mathrm{m}$ water domain. Normally incident, $y$-polarized illumination was applied through a periodic input port, with a corresponding receiving port beneath the substrate. Floquet periodic boundary conditions represented an infinite array. The complex refractive indices $\widetilde n=n+ik$ were $\widetilde n_{\mathrm{water}}=1.33+i10^{-5}$ \cite{pope1997absorption}, $\widetilde n_{\mathrm{SiO_2}}=1.45$, $\widetilde n_{\mathrm{a\text{-}Si}}=3.6+i0.02$, and $\widetilde n_{\mathrm{protein}}=1.46$ \cite{psarouli2015monolithically}. Adsorbed proteins were represented by a uniform effective layer using a transition boundary condition. Transmission spectra were sampled at $0.5\,\mathrm{nm}$ intervals and fitted with a Fano lineshape.

The metaatom dimensions shown in Fig.~\ref{fig:metasurface}(a) are the result of parameter tuning. The purpose of this tuning is to enable a fair comparison by aligning the resonance wavelength, FWHM, and visibility. This parameter adjustment process was performed through sparse grid scans of size factors and asymmetries, followed by minor manual adjustments. Figure~\ref{fig:metasurface}(c) shows the simulated transmission spectra with aligned resonances around $\lambda_{\mathrm{res}}=700\,\mathrm{nm}$ and a fitted Fano linewidth parameter of $\Gamma\approx4.9\,\mathrm{nm}$. The corresponding electric-field distributions at the resonance wavelength are shown in Fig.~\ref{fig:metasurface}(b).

Different geometries can reach the desired Q factor at different rates. As shown in Fig.~\ref{fig:metasurface}(d), all four geometries follow the quasi-BIC trend with varying asymmetry. The double rectangle shows the strongest ability to reach higher Q, followed by the double ellipse. The open ring also follows the quasi-BIC trend, but its accessible Q range is more limited as a strong resonance is still present under symmetric conditions. The crescent shows the weakest asymmetry--Q performance in this comparison.

Two sensitivity tests were performed for the four geometries under comparable resonance conditions. The bulk refractive-index sensitivity, defined as $S_{\mathrm{bulk}}=\Delta\lambda_{\mathrm{res}}/\Delta n$, measures the resonance wavelength shift caused by changes in the surrounding refractive index. As shown in Fig.~\ref{fig:metasurface}(e), the double ellipse exhibits the highest sensitivity of $236.40\,\mathrm{nm/RIU}$, followed by the double rectangle, open ring, and crescent with sensitivities of $205.11$, $184.60$, and $173.71\,\mathrm{nm/RIU}$, respectively. In contrast, the protein-layer sensitivity, defined as $S_{t_p}=\Delta\lambda_{\mathrm{res}}/\Delta t_p$, measures the wavelength shift caused by changes in the effective thickness of adsorbed protein. For layer thicknesses from $1$ to $6\,\mathrm{nm}$, Fig.~\ref{fig:metasurface}(f) shows that the open ring achieves the highest sensitivity of $4.83\,\mathrm{nm/nm}$, followed by the crescent, double ellipse, and double rectangle with sensitivities of $4.24$, $3.72$, and $3.69\,\mathrm{nm/nm}$, respectively. Both responses are approximately linear over the investigated ranges. The different rankings arise because surface-layer sensitivity depends on the interaction of the resonant electromagnetic fields with a localized protein layer, whereas bulk sensitivity reflects changes throughout the surrounding medium.

\begin{wrapfigure}[10]{r}{0.3\textwidth}
    \centering
    \vspace{-10pt}
    \includegraphics[width=\linewidth]{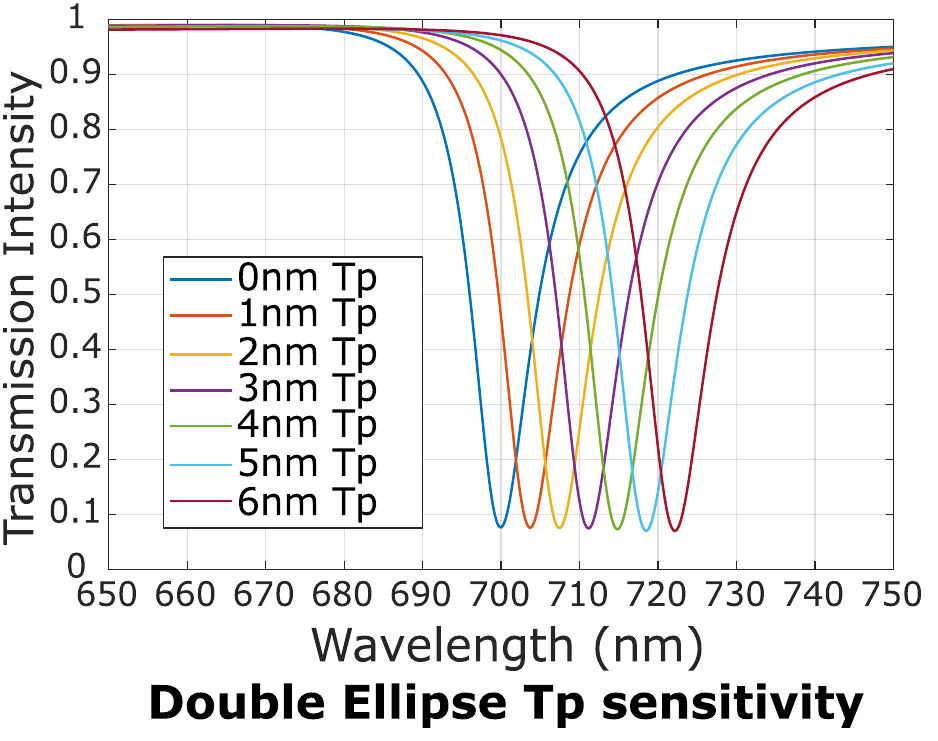}
    \caption{Simulated transmission spectra of the double-ellipse metasurface for effective protein-layer thicknesses of 0--6~nm.}
    \label{fig:tp-sensitivity}
    \vspace{-10pt}
\end{wrapfigure}
\begin{figure}
    \centering
    \includegraphics[width=0.6\linewidth]{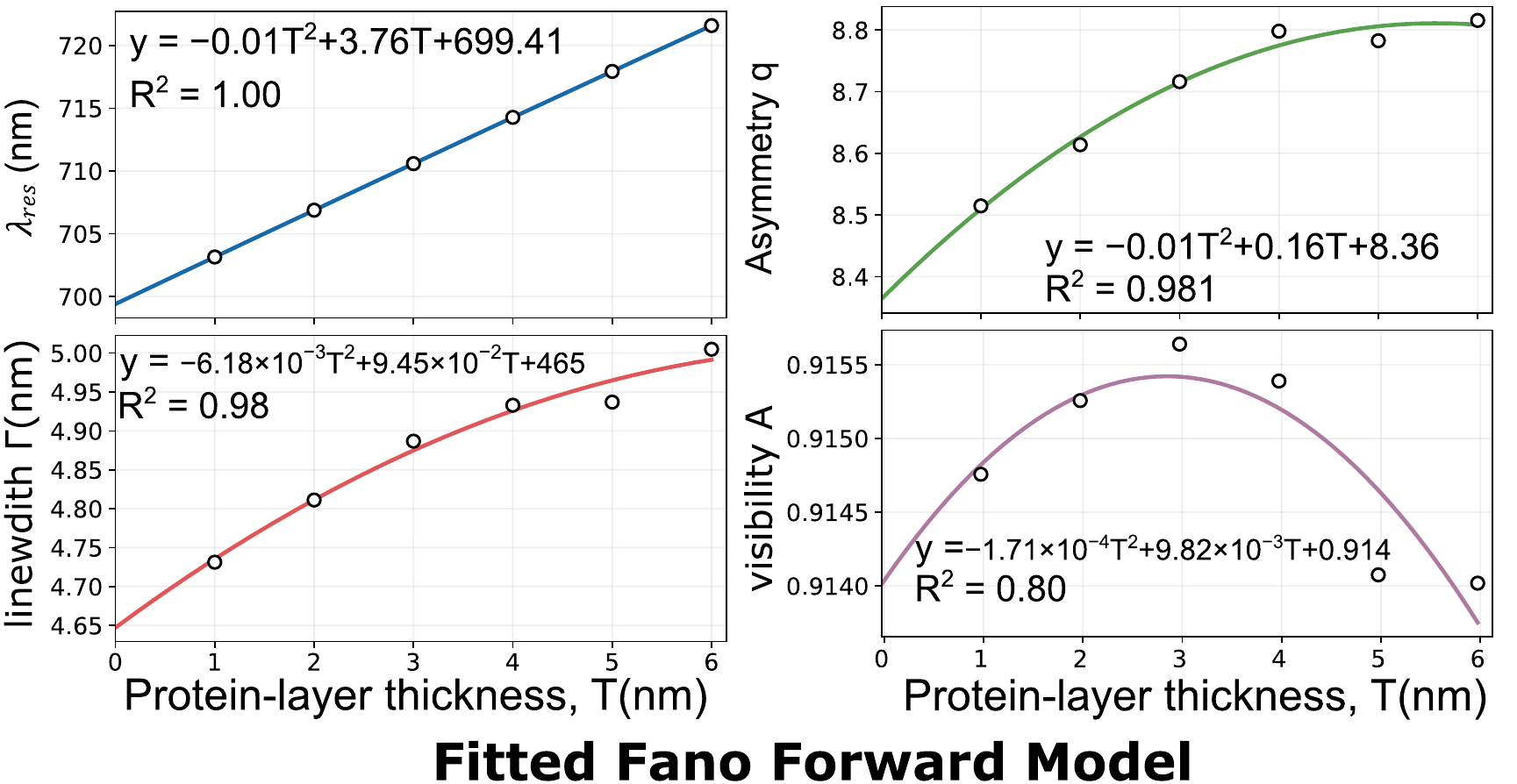}
    \caption{Fitted dependence of the Fano parameters, center wavelength $\lambda_{\mathrm{res}}$, linewidth $\Gamma$, asymmetry parameter $q$, and visibility $A$, on protein-layer thickness.}
    \label{fig:fano-forward-model}
\end{figure}

Nevertheless, we choose the double-ellipse design for subsequent database generation because, although it does not have the highest surface-layer thickness sensitivity, the change in its optical response is still sufficient for subsequent spectral decoding. It is also a design commonly used in similar research, is simple to fabricate, and is robust to errors in parameters such as the polarization angle. The protein-layer sensitivity calibration for the double ellipse (Fig.~\ref{fig:tp-sensitivity}) maps the effective thickness of adsorbed protein to the spectral response used by the forward model in Fig.~\ref{fig:fano-forward-model}. The forward model expresses the fitted Fano parameters as functions of protein-layer thickness for use in subsequent dataset generation.

\section{Surface-adsorption model}
The Langmuir model is employed to describe association and dissociation kinetics in affinity biosensors due to its computational efficiency, and ability to extract kinetic parameters from experimental measurements \cite{mccann2025review}. However, its deterministic formulation 
neglects the stochastic nature of individual binding events. Coupling Langmuir kinetics with Monte Carlo random-adsorption simulations provides a computationally efficient framework that preserves the macroscopic kinetic description while incorporating stochastic adsorption and desorption events. Compared with more computationally demanding approaches, such as Langevin dynamics \cite{yang2022dynamic}, Markov chain models \cite{hassibi2007noise}, and agent-based models \cite{lehnert2017dimensionality}, this hybrid method offers a practical balance between model simplicity and stochastic representation. Nevertheless, unlike fractal kinetic models \cite{sadana1994fractal} that account for heterogeneous binding behavior, the Langmuir--Monte Carlo framework does not inherently capture spatial variations in binding affinity, diffusion-limited transport, or nonspecific interactions unless these mechanisms are explicitly incorporated.

Adsorption and desorption are represented by the association and dissociation rate constants $k_{on}$ and $k_{off}$, respectively. The fractional surface coverage evolves according to
\begin{equation}
    \frac{d\theta}{dt}=k_{on}C(1-\theta)-k_{off}\theta,
\end{equation}
where $\theta$ is the fractional surface coverage and $C$ is the analyte concentration. The standard Langmuir model assumes that (i) the surface contains a finite number of identical binding sites, (ii) each site is either unoccupied or occupied by one molecule, (iii) adsorbed molecules do not interact, and (iv) molecules bind only to the predefined sites.

Protein binding onto the metaatom is simulated using a random-deposition Monte Carlo approach. The fractional coverage is $\theta=n/N$, where $N$ is the total number of binding sites and $n$ is the number of occupied sites. The same association and dissociation rates govern the random occupancy changes.

The Monte Carlo simulation represents proteins as spheres occupying binding sites on a regular grid, with identical $k_{on}$ and $k_{off}$ across the substrate, metaatom top surfaces, and sidewalls. Binding probabilities are independent of the local electromagnetic-field distribution. To connect the simulated surface coverage to the optical calibration established in Section~\ref{design}, the bound proteins are represented by an equivalent uniform layer. Its effective thickness $t_p(t)$ is calculated by distributing the volume of the adsorbed proteins over the corresponding binding-site area.
\begin{equation}
    t_p(t)=\frac{n(t)}{N}\frac{\frac{4}{3}\pi r^3}{(2r)^2}
    =\frac{\pi}{3}\frac{n(t)}{N}r.
\end{equation}

\begin{figure*}
    \centering
    \includegraphics[width=0.7\linewidth]{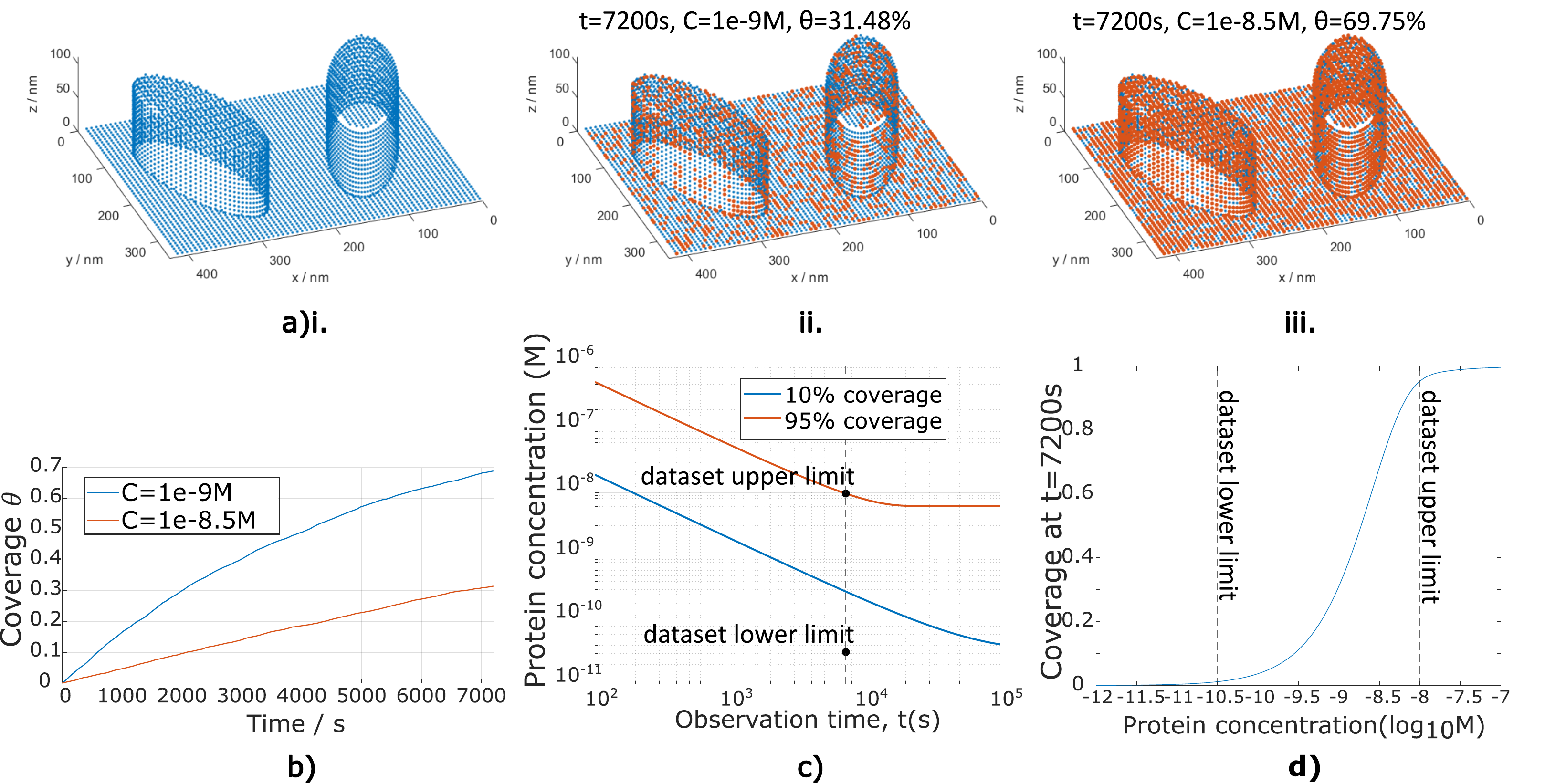}
    \caption{Langmuir binding simulation and selection of the concentration range. (a) Candidate binding sites on the dual-ellipse unit cell (i), and example occupancy patterns after $7200\,\mathrm{s}$ at (ii) $C=10^{-9}\,\mathrm{M}$, where $\theta=31.48\%$, and (iii) $C=10^{-8.5}\,\mathrm{M}$, where $\theta=69.75\%$; occupied and unoccupied sites are shown in contrasting colors. (b) Representative Monte Carlo coverage trajectories for the same concentrations over the $7200\,\mathrm{s}$ observation window. (c) Concentration required to reach $10\%$ or $95\%$ coverage as a function of observation time. 
    (d) Simulated coverage after $7200\,\mathrm{s}$ versus concentration, with dashed lines marking the dataset range from $10^{-10.5}$ to $10^{-8}\,\mathrm{M}$.}
    \label{fig:langmuir-model}
\end{figure*}
The uniform-layer approximation becomes less representative of individual protein adsorption at very low coverage, where the optical response depends strongly on the locations of bound molecules relative to the electromagnetic-field distribution. This spatial uncertainty is accounted for approximately in the noise model described in the following section. At high coverage, the surface approaches saturation, where molecular crowding and interactions may become important. To limit near-saturation conditions, we adopt $\theta=0.95$ as the upper coverage criterion for selecting the simulated concentration range.

The benchmark binding kinetic parameters were $k_{on}=5.58\times10^4\,\mathrm{M}^{-1}\mathrm{s}^{-1}$ and $k_{off}=1.79\times10^{-5}\,\mathrm{s}^{-1}$. These values were taken from alpha-fetoprotein (AFP) binding to immobilized anti-AFP antibodies on the gold surface of a piezoelectric quartz-crystal sensor \cite{chen2023rapid}. AFP was represented as a sphere with diameter $D=6.52\,\mathrm{nm}$, corresponding to a radius of $3.26\,\mathrm{nm}$ \cite{susini2021signal}. 
At each time step $\Delta t=1\,\mathrm{s}$, the numbers of binding and unbinding events are sampled as
\begin{equation}
\begin{aligned}
n_{\mathrm{bind}}
&\sim \mathrm{Binomial}(n_{\mathrm{empty}},p_{\mathrm{on}}),\\
n_{\mathrm{unbind}}
&\sim \mathrm{Binomial}(n_{\mathrm{occupied}},p_{\mathrm{off}}),
\end{aligned}
\end{equation}
where $n_{\mathrm{empty}}$ and $n_{\mathrm{occupied}}$ are the numbers of empty and occupied sites, $p_{\mathrm{on}}=k_{on}C\Delta t$, and $p_{\mathrm{off}}=k_{off}\Delta t$.

Figure~\ref{fig:langmuir-model} summarizes the spatial and temporal binding simulations and the concentration-range selection. The dataset was built by considering practical AFP concentrations, a reasonable observation time, and defined upper and lower coverage limits. The approach to steady state is exponential, and the required observation time increases as concentration decreases, as shown in Fig.~\ref{fig:langmuir-model}(c) and (d). We use an observation time of $7200\,\mathrm{s}$ and set the upper database boundary to $C=10^{-8}\,\mathrm{M}$, at which the simulated coverage reaches the defined saturation threshold of $\theta=0.95$ at the end of the observation. The curve corresponding to a coverage change of $\Delta\theta=0.10$ in Fig.~\ref{fig:langmuir-model}(c) is included only as an illustrative response threshold; it has not been experimentally validated and is not presented as a limit of detection. Instead, the lower boundary was retained as an exploratory input range with practical relevance to human AFP concentrations. The lower database boundary is $C=10^{-10.5}\,\mathrm{M}$. Using the reported AFP molecular mass of approximately $70\,\mathrm{kDa}$ \cite{susini2021signal}, the simulated interval from $10^{-10.5}$ to $10^{-8}\,\mathrm{M}$ corresponds to approximately $2.2$--$700\,\mathrm{ng/mL}$. A study of normal adult blood donors reported a mean serum AFP concentration of $3.04\,\mathrm{ng/mL}$ \cite{ball1992afp}. Current AASLD guidance recommends diagnostic imaging in at-risk patients with AFP levels of at least $20\,\mathrm{ng/mL}$ or rising AFP, while levels of $200$ or $400\,\mathrm{ng/mL}$ may be considered significant elevations depending on clinical context \cite{singal2023aasld}.

\section{Noise model and data generation}
The stochastic Langmuir simulation captures fluctuations in the number of bound proteins, while variations in their spatial distribution can introduce additional uncertainty in the optical response. Proteins located in regions of stronger electromagnetic fields may produce larger resonance shifts than proteins bound elsewhere, even at identical surface coverage. We approximate this spatial uncertainty using a Gaussian perturbation to the relationship between effective protein-layer thickness and resonance wavelength, expressed as
\begin{equation}
\Delta\lambda(t_p)=S_{t_p}t_p+\sigma_{\mathrm{uneven}}z,
    \qquad z\sim\mathcal{N}(0,1).
\end{equation}
The effective protein-layer thickness obtained from the binding simulation is converted into a time-dependent optical response using the Fano forward model in Section~\ref{design}. Fitted parameters describing the resonance center $\lambda_{\mathrm{res}}$, linewidth $\Gamma$, asymmetry $q$, and visibility $A$ are expressed as quadratic functions of protein-layer thickness. Substituting the thickness trajectory $t_p(t)$ into these functions allows the transmission spectrum to be generated at each observation time according to
\begin{equation*}
\begin{aligned}
T_{\mathrm{Fano}}(\lambda,t_p)
&= T_0-A(t_p)
\frac{[q(t_p)+\epsilon]^2}
{[1+q(t_p)^2](1+\epsilon^2)},\\
\epsilon
&= \frac{\lambda-\lambda_{\mathrm{res}}(t_p)}{\Gamma(t_p)}.
\end{aligned}
\end{equation*}

Measurements in an aqueous environment can be affected by fluid conditions, temperature variations, and other fluctuations. To account for variations in the spectral response beyond the stochastic binding trajectory, Gaussian perturbations are applied to the fitted Fano parameters. For each parameter $p$, the perturbed value is given by
\begin{equation*}
    p_{\mathrm{noisy}}(t_p)=p(t_p)+\sigma_p z,
    \qquad z\sim\mathcal{N}(0,1).
\end{equation*}
The perturbation magnitude $\sigma_p$ is defined as a fraction of the variation in each Fano parameter across the thickness calibration, with a noise fraction of $0.05$ used in this study. These parameter perturbations provide a simplified representation of optical-response variability, including effects associated with nonuniform protein adsorption and fluctuations in resonator properties.
Independent acquisition noise is also added to every intensity measurement of the time-resolved spectral entry:
\begin{equation*}
    T_{\mathrm{noisy}}(\lambda,t_p)
    =T_{\mathrm{Fano}}(\lambda,t_p)+\sigma_Tz,
    \qquad z\sim\mathcal{N}(0,1).
\end{equation*}

\begin{figure}[htbp]
    \centering
    \includegraphics[width=0.5\linewidth]{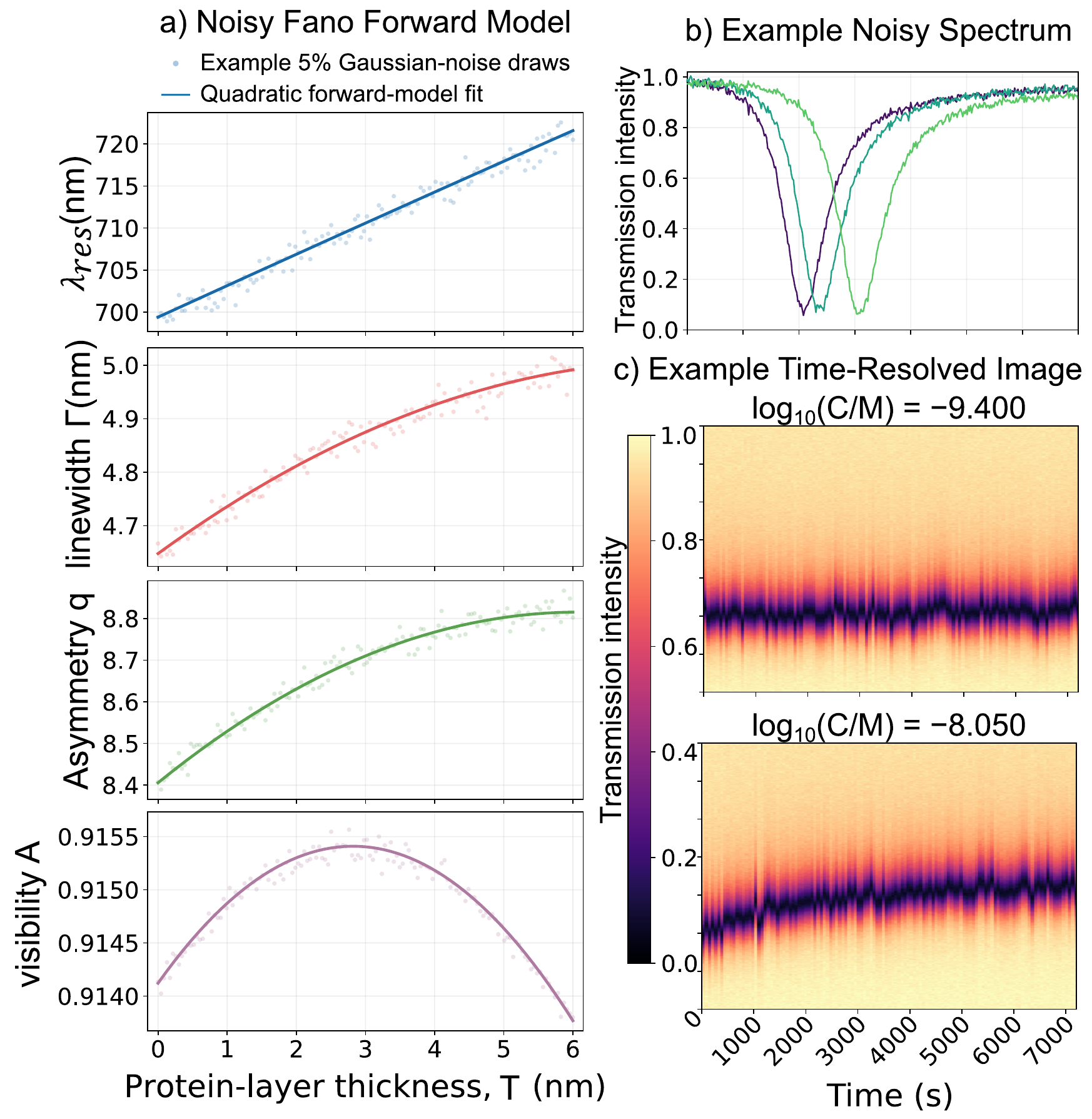}
    \caption{Generation of noisy time-resolved spectra. (a) Fano forward model with 5\% parameter noise. Solid curves show the forward model, and pale markers indicate samples. (b) Representative noisy spectra at different binding stages. (c) Wavelength--time transmission images over $7200\,\mathrm{s}$ at $\log_{10}(C/\mathrm{M})=-9.400$ and $-8.050$.}
    \label{fig:noisy-data-example}
\end{figure}

Figure~\ref{fig:noisy-data-example} illustrates the procedure for generating a time-resolved spectrum. Figure~\ref{fig:noisy-data-example}(a) shows how noise applied to the Fano-parameter functions perturbs the center wavelength $\lambda_{\mathrm{res}}$, linewidth $\Gamma$, asymmetry $q$, and visibility $A$, while Fig.~\ref{fig:noisy-data-example}(b) shows how pixel-level acquisition noise perturbs the sampled transmission values. Figure~\ref{fig:noisy-data-example}(c) shows that concatenating spectra along the Langmuir thickness trajectory produces a two-dimensional wavelength--time image in which each column represents the spectrum at one acquisition time.
Each simulated concentration therefore produces a two-dimensional transmission function of wavelength and time. The following section evaluates how well the resulting images can be decoded to recover concentration.

\section{ML decoding of time-resolved spectra}
Each wavelength--time image contains the full $7200\,\mathrm{s}$ simulated response. The data are sampled every $60\,\mathrm{s}$ and every $0.2\,\mathrm{nm}$, producing 121 time samples and 351 wavelength samples. The full-spectrum decoders therefore receive input tensors with dimensions $1\times351\times121$. The dataset contains 10,000 entries and is decoded using four methods.

All approaches perform concentration regression while holding $k_{on}$ and $k_{off}$ fixed. This restriction is necessary because the association term contains the product $k_{on}C$; without additional information, $k_{on}$ and $C$ cannot be identified independently from a single association trace. The regression target is $u=\log_{10}(C/\mathrm{M})$.

We consider two peak-tracking decoders. The simplest decoder uses only the resonance-minimum trajectory, as it is the most straightforward method to implement. At each time point, the wavelength of minimum transmission is extracted to form a one-dimensional peak trace. The first peak-based method assumes that $S_{t_p}$, $k_{on}$, and $k_{off}$ are known, converts the resonance trajectory to an effective-thickness trajectory, and fits the Langmuir response. The second supplies the standardized peak trajectory to an RBF-SVR model. SVR predicts continuous numerical values by finding a function that keeps prediction errors within a specified margin. This is a preferable choice here because the relationship between the resonance trajectory and log-concentration is inherently nonlinear because of the Langmuir kinetics. The RBF kernel allows SVR to learn this nonlinear mapping directly from the peak trajectories. Other linear approaches such as ridge regression are restricted to linear combinations of the input features.

To assess whether the additional information contained in the full wavelength--time response improves concentration estimation, we consider two full-spectrum decoders with increasing representational complexity. Rank-2 bilinear regression provides a parameter-efficient linear baseline that captures joint spectral--temporal variations. It is implemented because the wavelength--time response is highly structured, with correlated spectral and temporal variations in the Langmuir binding model.
\begin{equation}
\hat{y}=\beta_0+\sum_{r=1}^{R}\mathbf{a}_r^{\mathrm T}\mathbf{X}\mathbf{b}_r,
\end{equation}
where $\mathbf{X}$ is the two-dimensional input, $\mathbf{a}_r\in\mathbb{R}^{351}$ contains wavelength weights, $\mathbf{b}_r\in\mathbb{R}^{121}$ contains temporal weights, and $R=2$. The factors are estimated by alternating ridge regression, updating the wavelength factors while holding the temporal factors fixed, followed by updating the temporal factors while holding the wavelength factors fixed.

\begin{figure}
    \centering
    \includegraphics[width=0.6\linewidth]{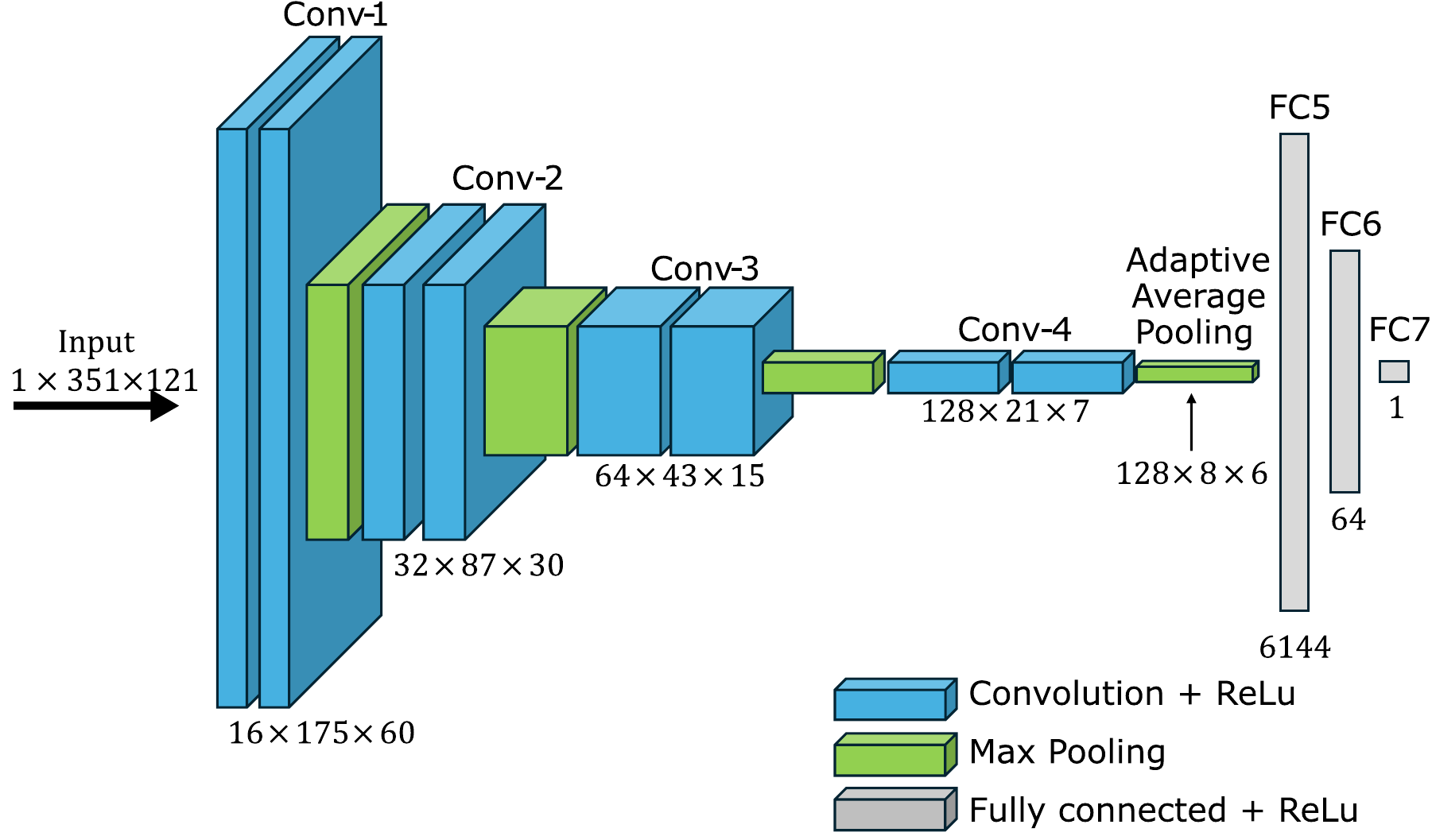}
    \caption{Architecture of the 2D CNN used for concentration regression. Blue blocks denote convolution--ReLU operations, green blocks denote pooling, and gray blocks denote fully connected layers.}
    \label{fig:cnn-architecture}
\end{figure}

Finally, the 2D CNN extends this approach by relaxing the low-rank linear assumption, allowing more complex, nonlinear interactions between spectral features and their temporal evolution to be learned directly from the wavelength--time response. Its hierarchical convolutional architecture captures local spectral--temporal patterns, potentially exploiting concentration-dependent variations that cannot be adequately described by separable linear components. The model treats each wavelength--time measurement as a single-channel image (Fig.~\ref{fig:cnn-architecture}). Its four convolutional stages produce 16, 32, 64, and 128 feature channels, respectively. Convolution--ReLU operations extract local wavelength--time features, while max pooling progressively reduces the spatial dimensions. After the fourth convolutional stage, adaptive average pooling produces a $128\times8\times6$ feature tensor. The resulting 6144 features are passed to a 64-unit fully connected layer and then to a scalar regression output for $\log_{10}(C/\mathrm{M})$.

\begin{figure*}
    \centering
    \includegraphics[width=0.8\linewidth]{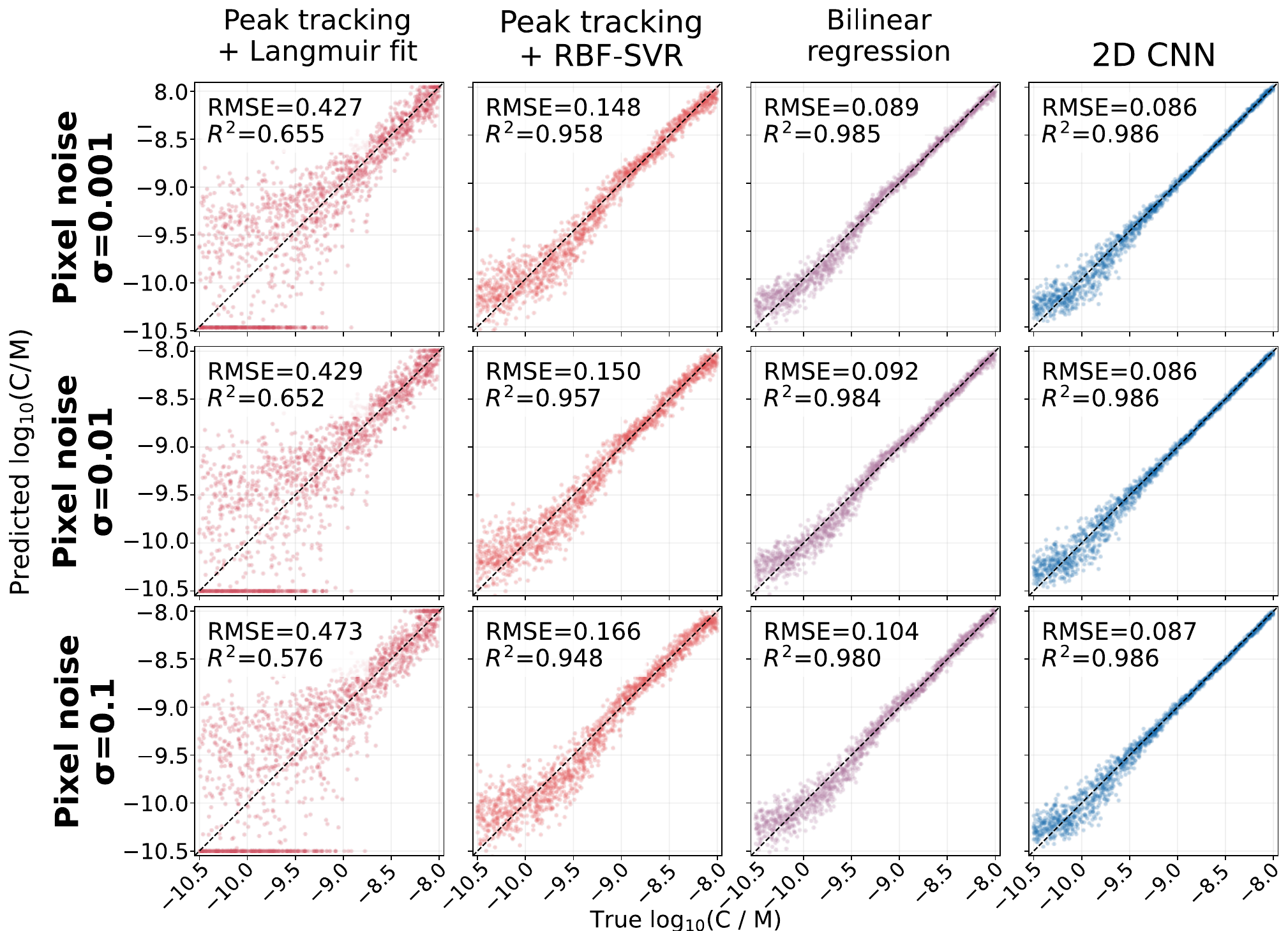}
    \caption{Concentration predictions from four decoders over the range $10^{-10.5}$--$10^{-8}\,\mathrm{M}$. Columns show peak tracking followed by Langmuir fitting, peak tracking followed by RBF-SVR, rank-2 bilinear regression of the full wavelength--time image, and the 2D CNN. Rows correspond to spectrum-pixel Gaussian noise levels $\sigma_T=0.001$, $0.01$, and $0.10$. Each panel compares predicted and true $\log_{10}(C/\mathrm{M})$; the dashed line denotes ideal agreement, and the inset reports the aggregate RMSE and $R^2$.}
    \label{fig:model-comparison}
\end{figure*}

The performance of the four methods is summarized in Fig.~\ref{fig:model-comparison} and Table~\ref{tab:rmse-comparison}. Peak tracking with Langmuir fitting has the poorest performance, with an RMSE of up to $0.4734$. Peak tracking with RBF-SVR improves the RMSE to at most $0.1665$. Retaining the full wavelength--time spectrum substantially improves performance relative to both peak-based approaches. The 2D CNN gives the lowest aggregate RMSE at all three noise levels, with values of $0.0858$, $0.0857$, and $0.0871$, respectively; bilinear regression provides the next-best performance, with values of $0.0890$, $0.0919$, and $0.1037$. The 2D CNN also shows the greatest tolerance to increasing Gaussian noise.

\begin{table}[htbp]
\centering
\caption{RMSE in $\log_{10}(C/\mathrm{M})$ for the four concentration-regression methods at three acquisition-noise levels. Each value was calculated from $n=1500$ predictions.}
\label{tab:rmse-comparison}
\footnotesize
\setlength{\tabcolsep}{3pt}
\begin{tabular}{lccc}
\hline
\textbf{Method}
& $\boldsymbol{\sigma_T=0.001}$
& $\boldsymbol{\sigma_T=0.01}$
& $\boldsymbol{\sigma_T=0.10}$ \\
\hline
Peak tracking + Langmuir fit & 0.4270 & 0.4285 & 0.4734 \\
Peak tracking + RBF-SVR      & 0.1483 & 0.1503 & 0.1665 \\
Bilinear regression          & 0.0890 & 0.0919 & 0.1037 \\
2D CNN                       & 0.0858 & 0.0857 & 0.0871 \\
\hline
\end{tabular}
\end{table}

\begin{figure*}
    \centering
    \includegraphics[width=0.8\linewidth]{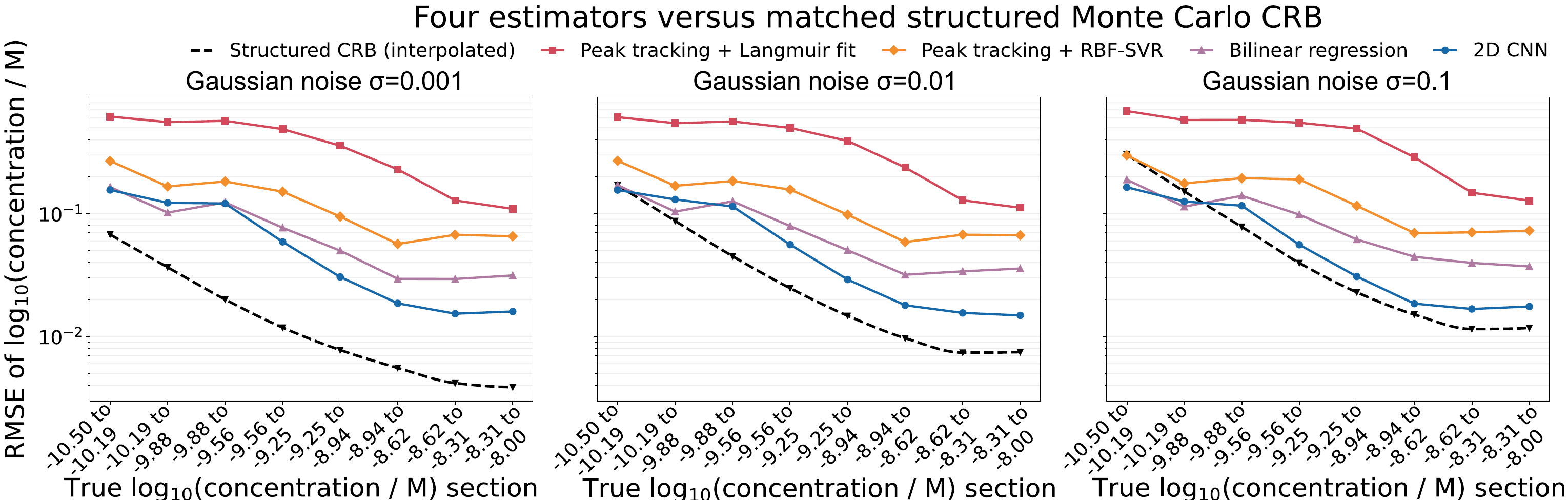}
    \caption{Concentration-resolved RMSE of the four estimators compared with the matched structured Monte Carlo CRB over $10^{-10.5}$--$10^{-8}\,\mathrm{M}$. Panels correspond to spectrum-pixel Gaussian noise levels $\sigma_T=0.001$, $0.01$, and $0.10$; the horizontal axis gives bins of true $\log_{10}(C/\mathrm{M})$. The interpolated dashed black curve is the local CRB for log-concentration, and the colored curves show empirical RMSE for the four decoders.}
    \label{fig:crb-comparison}
\end{figure*}
Aggregate errors can conceal substantial differences across the concentration range. We therefore compare concentration-binned errors with a Cram\'er--Rao reference, which describes the local precision available to an unbiased estimator under the assumed statistical model. At each concentration $C$, $N_{\mathrm{MC}}=1000$ independent wavelength--time images are generated without the final independent Gaussian acquisition-noise term and flattened into vectors $\mathbf{x}_i(C)$. We denote their sample average by $\bar{\mathbf{x}}(C)$ and place the centered vectors in the rows of $\mathbf{Z}$. The covariance model is
\begin{equation*}
    \boldsymbol{\Sigma}(C)
    =\frac{1}{N_{\mathrm{MC}}-1}\mathbf{Z}^{\mathrm T}\mathbf{Z}+\mathbf{D},
\end{equation*}
where $\mathbf{D}$ is the known covariance of the independently added Gaussian acquisition noise. Separating this term reduces the number of Monte Carlo realizations needed to estimate the structured component of the covariance.

The derivative of the mean image with respect to the logarithmic concentration coordinate is estimated by a centered finite difference between neighboring concentrations $C_-$, $C_+$,

\begin{equation*}
    \frac{\partial\bar{\mathbf{x}}}{\partial u}\bigg|_{C}
    \approx
    \frac{\bar{\mathbf{x}}(C_+)-\bar{\mathbf{x}}(C_-)}
    {u(C_+)-u(C_-)}.
\end{equation*}

We approximate the image distribution as Gaussian and treat its covariance as locally fixed with respect to $u=\log_{10}(C/\mathrm{M})$. The resulting mean-sensitivity contribution to the Fisher information is

\begin{equation*}
    I_u(C)=
    \left(\frac{\partial\bar{\mathbf{x}}}{\partial u}\right)^{\mathrm T}
    \boldsymbol{\Sigma}(C)^{-1}
    \left(\frac{\partial\bar{\mathbf{x}}}{\partial u}\right).
\end{equation*}

The standard deviation reference is $\sigma_{\mathrm{CRB},u}=I_u^{-1/2}$, expressed in the same log-concentration units as the RMSE. It characterizes the local estimation precision supported by the simulated spectra, with smaller values indicating greater available information. The calculation assumes a locally Gaussian distribution with fixed covariance and provides a consistent reference for comparing concentration-dependent prediction performance. As the reference is derived for unbiased estimation, differences from the empirical RMSE should also be interpreted in relation to prediction bias.

Figure~\ref{fig:crb-comparison} shows that the available concentration information decreases toward the exploratory lower boundary. At all three noise levels, the 2D CNN error is closest to the CRB at high concentrations, particularly above $10^{-9.5}\,\mathrm{M}$. Below $10^{-10}\,\mathrm{M}$, the CRB begins to increase. This trend is expected to be related to the nonuniform spatial distribution of adsorbed protein molecules and indicates reduced sensing information at the lower end of the investigated range. When the spectrum-pixel noise reaches $\sigma_T\geq0.01$, the RMSEs of the bilinear regression and 2D CNN begin to rise above the CRB, while both models become biased toward predicting higher concentrations.

A plausible mechanism for the upward bias is regression toward the mean near the lower boundary of the training range. At low concentrations, small binding-induced spectral changes can be obscured by stochastic binding fluctuations and optical noise, making responses from different concentrations difficult to distinguish. A learned regressor may then assign an intermediate concentration to these ambiguous inputs. Near the lowest training concentration, the alternative concentration labels lie above the true value, with no labels below the training boundary to balance them.

\section{Discussion}

\subsection{Sensitivity of the biosensing metasurface}

The sensitivity comparison demonstrates that bulk refractive-index sensitivity does not necessarily reflect sensitivity to adsorbed proteins. Although the double ellipse exhibits the highest bulk sensitivity, the open ring provides the strongest response to changes in effective protein-layer thickness. This difference arises from the spatial overlap between the resonant electromagnetic fields and the protein layer, which depends on the metaatom geometry and volume. While the resonance wavelength and linewidth were aligned to provide comparable optical conditions, differences in surface area, field distribution, and confinement remain. Consequently, the geometry rankings are specific to the investigated designs and calibration conditions. These findings highlight the importance of evaluating surface-layer sensitivity when designing metasurfaces for biosensing.

\subsection{Contextualization of the Langmuir model}

The Langmuir and Monte Carlo framework provides a computationally efficient description of stochastic protein binding but relies on simplified assumptions. Proteins are represented as spheres occupying predefined binding sites with identical association and dissociation rates, while their optical response is approximated by a uniform effective layer. This neglects variations in protein orientation, binding affinity, and local electromagnetic-field interactions. More realistic models could account for heterogeneous binding sites, protein geometry, spatially dependent optical responses \cite{latour2015langmuir}.

The kinetic parameters were obtained from measurements of AFP binding on a different sensing platform \cite{chen2023rapid} and may not accurately describe binding on the proposed amorphous-silicon and silica metasurface. Their values can depend on surface functionalization, receptor immobilization, fluid conditions, and nonspecific adsorption. The selected $7200\,\mathrm{s}$ observation window and concentration range therefore characterize the assumed binding kinetics rather than experimentally established operating limits. Future work could investigate surface functionalization and selective receptor placement near regions of strong electromagnetic fields to achieve more effective binding and reduce measurement time.

\subsection{CNN as a time-resolved spectrum decoder}

The results demonstrate that retaining the full wavelength--time spectrum improves concentration estimation compared with peak tracking under the investigated noise conditions. Both full-spectrum methods outperform the peak-based approaches, while the CNN achieves the lowest aggregate error and shows the greatest robustness to increasing acquisition noise. However, prediction accuracy decreases at low concentrations, where weak binding-induced spectral changes become difficult to distinguish from stochastic fluctuations. The observed upward prediction bias further indicates that reliable estimation near the lower concentration boundary remains challenging.

The simulated noise model includes stochastic binding, perturbations to the Fano parameters, and independent acquisition noise. It assumes that protein distribution non-uniformity is independent of protein layer thickness. However, these factors may be correlated in practice, as lower protein coverage could lead to greater uncertainty due to non-uniformity. It also excludes other experimental effects such as baseline drift, parasitic interference, or nonspecific binding.

Furthermore, concentration estimation assumes fixed association and dissociation rate constants. Since the Langmuir association term contains the product $k_{on}C$, these quantities cannot be independently recovered from a single association trace without additional information. Future work could incorporate a dissociation phase to estimate $k_{off}$ alongside the association response, potentially improving kinetic characterization. Extension to other biomarkers or simultaneous biomarker classification would require suitable surface functionalization, biomarker-specific kinetic calibration, and experimental validation. These developments are necessary to establish whether the advantages of full-spectrum decoding generalize.

\section{Conclusion}

This work investigated whether the information contained in the full time-resolved optical response of a quasi-BIC metasurface can improve protein concentration estimation beyond conventional resonance tracking. By connecting stochastic Langmuir binding dynamics with a thickness-calibrated Fano model, we established a simulation framework that relates protein concentration to the evolution of the optical spectrum. The comparison of decoding methods showed that retaining the complete spectral response provides more accurate and noise-robust concentration estimates than tracking the resonance wavelength alone. However, this advantage diminishes at low concentrations, where weak binding signals and stochastic fluctuations limit the available information and introduce prediction bias. These findings suggest that improving biosensing performance requires not only sensitive metasurface designs but also effective use of the information contained in their dynamic optical responses.

\bibliographystyle{IEEEtran}
\bibliography{ref}
\end{document}